\pdfoutput=1
\documentclass[aps,prd,a4paper,preprint,preprintnumbers,titlepage,
nofootinbib,superscriptaddress]{revtex4-2}

\usepackage[a4paper, hdivide={1.91cm,,1.165cm},
vdivide={1.83cm,,3.0cm}]{geometry}

\usepackage{graphicx}
\graphicspath{{figures/}}
\usepackage[hyperfootnotes=false,colorlinks=true,citecolor=blue,urlcolor=blue]{hyperref}
\usepackage{amsfonts,amsmath,amssymb}
\usepackage{bm}
\usepackage{slashed}
\usepackage{multirow}
\usepackage{setspace}
\usepackage{orcidlink}
\usepackage{caption}

\allowdisplaybreaks[1]
\newcommand{\GeV}{\mathrm{GeV}}
\newcommand{\MeV}{\mathrm{MeV}}
\newcommand{\keV}{\mathrm{keV}}

\newcommand{\GGc}{\big\langle \frac{\alpha_s}{\pi}G^2\big\rangle}
\newcommand{\qbarq}{\langle \bar q q\rangle}

\newcommand{\Xs}{X(3872)}
\newcommand{\mixc}{\langle \bar q g_s\sigma G q\rangle}
\newcommand{\ggc}{\langle g_s^2 G^2\rangle}

\newcommand{\thetaMix}{28.8}
\newcommand{\thetaErr}{2.1}
\newcommand{\thetaWang}{21.6}
\newcommand{\gRhoOmegaLHCb}{0.29\pm0.04}
\newcommand{\sqsZeroX}{0.6}
\newcommand{\sqsZeroErr}{0.1}
\newcommand{\DeightMax}{15}
\newcommand{\PCmin}{50}
\newcommand{\sqsZeroChi}{0.5}
\newcommand{\cThetaVal}{0.279}
\newcommand{\GammaXexp}{1.19\pm0.21}
\newcommand{\GammaZeroExp}{118\pm61}
\newcommand{\BESIIIratioOne}{0.88^{+0.33}_{-0.27}\pm0.10}
\newcommand{\BelleRatioZero}{2.3\pm0.8\pm0.4}
\newcommand{\BelleLimitOne}{2.6}
\newcommand{\BelleLimitTwo}{1.3}
\newcommand{\GluonShareMin}{2}
\newcommand{\GluonShareMax}{7}
\newcommand{\DsevenOneNew}{3}
\newcommand{\GammaTwoSig}{51\pm30}

\newcommand{\ConnOneDiqA}{5.4^{+4.4}_{-2.8}}

\newcommand{\LCZeroMol}{77^{+31}_{-27}}

\newcommand{\LCOneMol}{17.5^{+10.1}_{-7.6}}

\newcommand{\LCTwoMol}{48^{+19}_{-15}}

\newcommand{\LCZeroDiq}{67^{+30}_{-24}}

\newcommand{\LCokMol}{84}
\newcommand{\LCRzeroOneErr}{4.27^{+1.59}_{-0.88}}
\newcommand{\LCRzeroTwoErr}{1.57^{+0.36}_{-0.27}}
\newcommand{\BuF}{25}
\newcommand{\BuFour}{24}
\newcommand{\BuLam}{15}
\newcommand{\ThCenMin}{20}
\newcommand{\ThCenMax}{31}
\newcommand{\thetaMaiani}{20}
\newcommand{\thetaNN}{23.5}
\newcommand{\GammaZeroWinA}{112^{+28}_{-21}}
\newcommand{\GammaZeroWinB}{5.8^{+7.4}_{-4.4}}
\newcommand{\BesLimTwo}{1.1}
\newcommand{\BesLimRat}{4.5}
\newcommand{\ShBesRat}{59}

\newcommand{\ShHardZero}{30}
\newcommand{\UnatZero}{0.44}

\newcommand{\ShHardOne}{22}
\newcommand{\UnatOne}{0.45}

\newcommand{\ShHardTwo}{48}
\newcommand{\UnatTwo}{0.46}
\newcommand{\GtotOneVarA}{7}
\newcommand{\GtotOneVarB}{33}
\newcommand{\GtotTwoVarA}{2}
\newcommand{\GtotTwoVarB}{18}
\newcommand{\PoleTotMin}{56}
\newcommand{\PoleTotMax}{94}
\newcommand{\HardGZeroMin}{2.3}
\newcommand{\HardGZeroMax}{5.1}
\newcommand{\HardGOneMin}{1.3}
\newcommand{\HardGOneMax}{1.4}
\newcommand{\HardGTwoMin}{2.5}
\newcommand{\HardGTwoMax}{2.8}
\newcommand{\deltaPi}{0.16\pm0.05}
\newcommand{\omegaFour}{0.16\pm0.08}
\newcommand{\muDA}{1.5}
\newcommand{\MsMin}{3.5}
\newcommand{\MsMax}{4.5}
\newcommand{\MsMid}{4}

\begin{document}

\title{Isospin-violating decays $X(3872)\to\pi^0\chi_{cJ}$ in QCD sum rules}

\author{T.~M.~Aliev\,\orcidlink{0000-0001-8400-7370}}
\email{taliev@metu.edu.tr}
\affiliation{Department of Physics, Middle East Technical University,
Ankara, 06800, Turkey}

\author{S.~Bilmis\,\orcidlink{0000-0002-0830-8873}}
\email{sbilmis@metu.edu.tr}
\affiliation{Department of Physics, Middle East Technical University,
Ankara, 06800, Turkey}
\affiliation{TUBITAK ULAKBIM, Ankara, 06510, Turkey}

\author{M.~Savci\,\orcidlink{0000-0002-6221-4595}}
\email{savci@metu.edu.tr}
\affiliation{Department of Physics, Middle East Technical University,
Ankara, 06800, Turkey}

\date{\today}

\begin{abstract}
Motivated by the recent evidence for $\Xs\to\pi^0\chi_{c0}$, we study the isospin-violating decays $\Xs\to\pi^0\chi_{cJ}$ ($J=0,1,2$) within three-point and light-cone QCD sum rules, using molecular and diquark--antidiquark interpolating
currents. The three-point sum rules do not reproduce the observed dominance of the $\pi^0\chi_{c0}$ channel. From the light-cone sum rules, we obtain for both currents
\begin{align*}
\frac{\Gamma(\pi^0\chi_{c0})}{\Gamma(\pi^0\chi_{c1})}=\LCRzeroOneErr,\qquad \frac{\Gamma(\pi^0\chi_{c0})}{\Gamma(\pi^0\chi_{c2})}=\LCRzeroTwoErr.
\end{align*}
For the isospin mixing angle $\theta=\thetaMix^\circ$ obtained from the LHCb data, the width $\Gamma(\pi^0\chi_{c0})$ is $\LCZeroMol~\keV$ for the molecular and $\LCZeroDiq~\keV$ for the diquark--antidiquark current. These results are compatible with the experimental data, including the
observed dominance of the $\pi^0\chi_{c0}$ channel. More precise measurements of the $\pi^0\chi_{c1}$ and $\pi^0\chi_{c2}$ channels would test the predicted hierarchy.
\end{abstract}

\maketitle

\section{Introduction}
\label{sec:intro}

The $\Xs$, observed by the Belle Collaboration in 2003~\cite{Belle:2003nnu}, does not fit the quark-model pattern of charmonium. Its mass coincides with the
$D^0\bar D^{*0}$ threshold within a few hundred keV, its width is about one MeV, and its quantum numbers are $J^{PC}=1^{++}$~\cite{ParticleDataGroup:2026mpi}. Molecular,
compact tetraquark, and mixed charmonium--molecule interpretations have been proposed, and none of them has been established; see the
reviews~\cite{Nielsen:2009uh,Chen:2016qju,Guo:2017jvc,Brambilla:2019esw,Albuquerque:2018jkn}.

The isospin-violating decays of the $\Xs$ provide information on its internal structure. The ratio of the $J/\psi\rho$ and $J/\psi\omega$ modes is of order one, although the $\rho$ channel is forbidden by isospin for an
isoscalar state. The LHCb Collaboration has measured the ratio of the couplings, $g_{\Xs\to\rho^0J/\psi}/g_{\Xs\to\omega J/\psi}=\gRhoOmegaLHCb$~\cite{LHCb:2022jez}. The transitions $\Xs\to\pi^0\chi_{cJ}$ ($J=0,1,2$) form a second group of such
decays, and their relative rates depend on the structure of the $\Xs$. For a pure charmonium state, the $\pi^0\chi_{c0}$ mode vanishes at leading order of the QCD multipole expansion, whereas for a four-quark state
heavy-quark spin symmetry predicts comparable rates for all three channels~\cite{Dubynskiy:2007tj}.

The first observation of $\Xs\to\pi^0\chi_{c1}$ was reported by the BESIII Collaboration, with
$\Gamma(\pi^0\chi_{c1})/\Gamma(\pi^+\pi^-J/\psi)=\BESIIIratioOne$ and the limit $\Gamma(\pi^0\chi_{c2})/\Gamma(\pi^+\pi^-J/\psi)<\BesLimTwo$~\cite{BESIII:2019esk}. A later search for $\pi^0\chi_{c0}$ gave the limit
$\Gamma(\pi^0\chi_{c0})/\Gamma(\pi^0\chi_{c1})<\BesLimRat$~\cite{BESIII:2022kow}. Recently, the Belle and Belle~II
Collaborations reported the first evidence of $\Xs\to\pi^0\chi_{c0}$, with a significance of $3.4\sigma$ and
$\Gamma(\pi^0\chi_{c0})/\Gamma(\pi^+\pi^-J/\psi)=\BelleRatioZero$, together with the limits $\Gamma_0/\Gamma_1>\BelleLimitOne$ and
$\Gamma_0/\Gamma_2>\BelleLimitTwo$, where $\Gamma_J\equiv\Gamma(\Xs\to\pi^0\chi_{cJ})$~\cite{Belle:2026eoy}.

These transitions have been studied with the QCD multipole expansion and heavy-quark spin
symmetry~\cite{Dubynskiy:2007tj}, in effective field theories of the $D\bar D^*$ system~\cite{Fleming:2008yn,Fleming:2011xa,Mehen:2015efa},
with hadronic loops and phenomenological Lagrangians~\cite{Dong:2009yp,Zhou:2019swr,Wu:2021udi,Achasov:2024ezv,Jia:2025xil}, and with
Fierz rearrangements of four-quark currents~\cite{Chen:2019eeq}. The predicted ratios $\Gamma_0:\Gamma_1:\Gamma_2$ differ widely. Within QCD sum rules, only the $\pi^0\chi_{c1}$ channel has been
calculated~\cite{Wang:2023sii}, with a width more than an order of magnitude below the value derived from the BESIII measurement. A calculation of all three channels in the same framework is therefore needed, so that their
ratios can be compared with the recent data.

In this work, we calculate the couplings and the widths of the $\Xs\to\pi^0\chi_{cJ}$ decays within QCD sum rules, using a molecular $D\bar D^*$ current and a diquark--antidiquark current. We employ both three-point sum
rules and light-cone sum rules~\cite{Belyaev:1994zk,Khodjamirian:2020mlb}. To our knowledge, the $\pi^0\chi_{c0}$ and $\pi^0\chi_{c2}$ channels are studied here for
the first time within QCD sum rules.

The paper is organized as follows. In Sec.~\ref{sec:framework}, we derive the three-point and the light-cone sum rules for the couplings. In Sec.~\ref{sec:numerics}, we present the numerical analysis and compare our results with the
experimental data and with other approaches. Our conclusions are summarized in Sec.~\ref{sec:conclusion}.

\section{Calculation of the coupling constants\texorpdfstring{\protect\\}{ }of the \texorpdfstring{$\Xs\to\pi^0\chi_{cJ}$}{X(3872) to pi0 chi\_cJ} decays}
\label{sec:framework}

We consider the decays
\begin{equation}
X(p',\varepsilon)\to\pi^0(q)\,\chi_{cJ}(p,\varepsilon'),
\label{eq:process}
\end{equation}
where $p'=p+q$, and $\varepsilon$ and $\varepsilon'$ are the polarization vectors (for $\chi_{c2}$, the polarization tensor) of the
initial and final states. The couplings $g_J$ ($J=0,1,2$) are defined by
\begin{equation}
\langle\pi^0\chi_{c0}|X\rangle=g_0\,\varepsilon\cdot q, \qquad
\langle\pi^0\chi_{c1}|X\rangle=g_1\,\epsilon^{\alpha\beta\rho\sigma}\varepsilon_\alpha\varepsilon'^*_\beta p_\rho q_\sigma, \qquad
\langle\pi^0\chi_{c2}|X\rangle=g_2\,\varepsilon'^*_{\alpha\beta}\varepsilon^\alpha q^\beta .
\label{eq:vertices}
\end{equation}
For $\chi_{c2}$, only the structure with the lowest power of the pion momentum is kept.
These couplings can be determined from the three-point correlation function
\begin{equation}
\Pi_\mu(p,q)=i^2\int d^4x\,d^4y\,e^{ipx}e^{iqy}\,\big\langle0\big|T\big\{j^{\chi}(x)\,J_5(y)\,J^\dagger_\mu(0)\big\}\big|0\big\rangle,
\label{eq:corr3}
\end{equation}
where $j^\chi$ is the current of the $\chi_{cJ}$ meson (its Lorentz indices are suppressed) and $J_5=(\bar u i\gamma_5u-\bar di\gamma_5d)/\sqrt2$
is the pion current. Since the internal structure of the $\Xs$ is not established, we use two interpolating currents, a molecular and a diquark--antidiquark one. The molecular current is~\cite{Lee:2008uy,Matheus:2009vq}
\begin{equation}
J^q_\mu=\frac{1}{\sqrt2}\Big[(\bar q_a\gamma_5c_a)(\bar c_b\gamma_\mu q_b)-(\bar q_a\gamma_\mu c_a)(\bar c_b\gamma_5q_b)\Big],
\label{eq:Jmol}
\end{equation}
and the diquark--antidiquark current is~\cite{Matheus:2006xi}
\begin{equation}
J^q_\mu=\frac{i\epsilon_{abc}\epsilon_{dec}}{\sqrt2}\Big[(q_a^TC\gamma_5c_b)(\bar q_d\gamma_\mu C\bar c_e^T)
+(q_a^TC\gamma_\mu c_b)(\bar q_d\gamma_5C\bar c_e^T)\Big],
\label{eq:Jdiq}
\end{equation}
where $a$, $b$, $c$, $d$, and $e$ are color indices and $C$ is the charge-conjugation matrix. Both currents have $C=+1$. Isospin violation is introduced
through the mixing between the currents $J^u_\mu$ and $J^d_\mu$~\cite{Navarra:2006nd,Wang:2023sii},
\begin{equation}
J_\mu=\cos\theta\,J^u_\mu+\sin\theta\,J^d_\mu ,
\label{eq:Jmix}
\end{equation}
where $\theta=45^\circ$ corresponds to a pure isoscalar. For the interpolating currents of the $\chi_{c0}$, $\chi_{c1}$, and
$\chi_{c2}$ mesons, we use
\begin{equation}
j=\bar cc,\qquad
j_\nu=\bar c\gamma_\nu\gamma_5c,\qquad
j_{\rho\sigma}=\frac{i}{2}\big[\bar c\gamma_\rho\overleftrightarrow{D}_{\!\sigma} c+(\rho\leftrightarrow\sigma)\big],
\label{eq:jchi}
\end{equation}
respectively~\cite{Aliev:2010ac}. Here, $\overleftrightarrow{D}_{\!\sigma}$ is the covariant derivative acting on both sides,
\begin{equation}
\overleftrightarrow{D}_{\!\sigma}=\frac12\big[\overrightarrow{D}_\sigma-\overleftarrow{D}_\sigma\big],\qquad
\overrightarrow{D}_\sigma=\overrightarrow{\partial}_\sigma-ig_st^nA^n_\sigma,\qquad
\overleftarrow{D}_\sigma=\overleftarrow{\partial}_\sigma+ig_st^nA^n_\sigma ,
\label{eq:Dcov}
\end{equation}
where $A^n_\sigma$ is the gluon field, $t^n=\lambda^n/2$, and $\lambda^n$ are the Gell-Mann matrices.

The hadronic side of the correlation function is obtained by inserting complete sets of states with the quantum numbers of the three
currents and isolating the ground states. The matrix elements appearing in the calculation of the
hadronic side are defined as
\begin{equation}
\begin{aligned}
\langle0|J_\mu|X\rangle&=\lambda_X\varepsilon_\mu, &\qquad
\langle0|j|\chi_{c0}\rangle&=f_0m_0, &\qquad
\langle0|j_\nu|\chi_{c1}\rangle&=f_1m_1\varepsilon'_\nu,\\[4pt]
\langle0|j_{\rho\sigma}|\chi_{c2}\rangle&=f_2m_2^3\varepsilon'_{\rho\sigma}, &\qquad
\langle0|J_5|\pi^0\rangle&=f_\pi\mu_\pi, &\qquad
\mu_\pi&=\frac{m_\pi^2}{m_u+m_d}.
\end{aligned}
\label{eq:matrix}
\end{equation}
The isospin structure of Eq.~\eqref{eq:Jmix} and of the pion current gives
every $\pi^0\chi_{cJ}$ amplitude the common factor $\xi=(\cos\theta-\sin\theta)/\sqrt2$, so that $g_J=\xi\,G_J$.

On the QCD side, the correlation function is calculated in the deep Euclidean region, where the operator product expansion (OPE) is applicable. After applying
Wick's theorem, it contains the propagators of the light and heavy quarks. For the light-quark propagator we use the following expression~\cite{Wang:2023sii}:
\begin{equation}
S_{ij}(x)=\frac{i\slashed{x}}{2\pi^2x^4}\delta_{ij}-\frac{\qbarq}{12}\delta_{ij}-\frac{x^2\mixc}{192}\delta_{ij}
-\frac{ig_sG^n_{\alpha\beta}t^n_{ij}}{32\pi^2x^2}\big(\slashed{x}\sigma^{\alpha\beta}+\sigma^{\alpha\beta}\slashed{x}\big)
-\frac{1}{8}\langle\bar q_j\sigma_{\mu\nu}q_i\rangle\sigma^{\mu\nu}+\dots\,.
\label{eq:lightprop}
\end{equation}
For the charm-quark
propagator we use the momentum-space expression in the Fock--Schwinger gauge up to two gluon field strengths~\cite{Reinders:1984sr},
\begin{equation}
\begin{aligned}
S^c_{ij}(x)=\int\frac{d^4k}{(2\pi)^4}\,e^{-ik\cdot x}\bigg\{&\frac{i(\slashed{k}+m_c)}{k^2-m_c^2}\,\delta_{ij}
-\frac{ig_s}{4}\,G^n_{\alpha\beta}t^n_{ij}\,
\frac{\sigma^{\alpha\beta}(\slashed{k}+m_c)+(\slashed{k}+m_c)\sigma^{\alpha\beta}}{(k^2-m_c^2)^2}\\
&+\frac{i\ggc}{12}\,\delta_{ij}\,\frac{m_c\,(k^2+m_c\slashed{k})}{(k^2-m_c^2)^4}+\dots\bigg\}.
\end{aligned}
\label{eq:heavyprop}
\end{equation}

When the light quarks of $J^q_\mu$ produce the pion locally, the charm quarks are left in the scalar operator $\bar cc$ for both currents, in agreement with the Fierz rearrangement of Ref.~\cite{Chen:2019eeq}. Only $\chi_{c0}$ is therefore produced at leading order,
whereas the $\chi_{c1}$ and $\chi_{c2}$ channels require a gluon exchanged between the light and the heavy quarks.

\subsection{Three-point sum rules}
\label{sec:threepoint}

We consider the invariant functions $\Pi_J(p'^2,p^2,q^2)$ multiplying the structures $q_\mu$ for $J=0$,
$\epsilon_{\mu\nu\alpha\beta}p^\alpha q^\beta$ for $J=1$, and $g_{\mu\rho}q_\sigma+g_{\mu\sigma}q_\rho$ for $J=2$. Then, for the hadronic side, we get
\begin{equation}
\Pi^{\rm had}_J=\frac{\lambda_X\mathcal N_J\,f_\pi\mu_\pi\,G_J}{(m_X^2-p'^2)(m_J^2-p^2)(m_\pi^2-q^2)}
+\frac{C'_J}{(m_J^2-p^2)(m_\pi^2-q^2)}+\dots,
\label{eq:had}
\end{equation}
where $\mathcal N_0=f_0m_0$, $\mathcal N_1=f_1m_1$, and $\mathcal N_2=f_2m_2^3/2$; the factor $1/2$ for $J=2$ comes from the polarization sum of the
$\chi_{c2}$. The second term describes the higher resonances and the continuum of the $X$ channel, with
\begin{equation}
C'_J=\int_{s'_0}^{\infty}ds'\,\frac{\rho'_J(s')}{s'-p'^2},
\label{eq:Cprime}
\end{equation}
where $s'_0$ is the threshold of these states and $\rho'_J$ is their spectral density. The ellipsis denotes the contributions of the excited
states in the $\chi_{cJ}$ and pion channels.

The condensate terms on the QCD side do not depend on $p'^2$. The higher states of the $X$ channel can therefore not be suppressed by a Borel transformation in $p'^2$, and their contribution $C'_J$ remains in the sum
rules. The condensate terms are of two types. If no gluon is exchanged between the light and the charm quarks, the correlation function is a product of two two-point functions. These factorizable terms describe two mesons that
propagate independently of each other~\cite{Lucha:2019pmp,Lucha:2019cpe} and do not determine the coupling of the $X$. Only the nonfactorizable terms, in which such a gluon is exchanged, contain information on this coupling.

On the hadronic side, we set $p'^2=p^2$~\cite{Navarra:2006nd,Wang:2017lot,Wang:2023sii}, which is exact in the soft-pion limit $q\to0$. The poles of the $X$ and
the $\chi_{cJ}$ then separate,
\begin{equation}
\frac{1}{(m_X^2-p^2)(m_J^2-p^2)}=\frac{1}{m_X^2-m_J^2}\bigg[\frac{1}{m_J^2-p^2}-\frac{1}{m_X^2-p^2}\bigg].
\label{eq:partial}
\end{equation}
We apply the double Borel transformation with respect to $-p^2$ and $-q^2$, with equal Borel parameters $M^2$. It replaces
each pole $1/(m^2-p^2)$ by $e^{-m^2/M^2}$ and the pion pole by $e^{-m_\pi^2/M^2}\simeq1$. The hadronic side becomes
\begin{equation}
\lambda_X\mathcal N_J\,f_\pi\mu_\pi\,G_J\,A_J(M^2)+C'_J\,e^{-m_J^2/M^2},
\label{eq:hadB}
\end{equation}
where
\begin{equation*}
A_J(M^2)=\frac{e^{-m_J^2/M^2}-e^{-m_X^2/M^2}}{m_X^2-m_J^2}.
\end{equation*}
We denote by $\Pi_J(M^2)$ the QCD side after the Borel transformation and the subtraction of the continuum of the $\chi_{cJ}$ channel above the threshold $s_0$. Since $C'_J$ is
an unknown function, we compare two prescriptions. In the first one, we set $C'_J=0$, as in Ref.~\cite{Wang:2023sii}, and obtain
\begin{equation}
\lambda_X\mathcal N_J\,f_\pi\mu_\pi\,G_J\,A_J(M^2)=\Pi_J(M^2).
\label{eq:srA}
\end{equation}
In the second one, we multiply by $e^{m_J^2/M^2}$ and eliminate $C'_J$ with the derivative with respect to $1/M^2$, which leaves only exponentially suppressed contributions of the higher states,
\begin{equation}
\lambda_X\mathcal N_J\,f_\pi\mu_\pi\,G_J=e^{m_X^2/M^2}\bigg[m_J^2+\frac{d}{d(1/M^2)}\bigg]\Pi_J(M^2).
\label{eq:srB}
\end{equation}
The difference between the two prescriptions measures the effect of the higher states of the $X$ channel.

As a result, for the invariant functions, we get
\begin{equation}
\begin{aligned}
\Pi_0(M^2)&=\int_{4m_c^2}^{s_0}ds\,\big[\rho^{(3)}_0(s)+\rho^{(5)}_0(s)\big]e^{-s/M^2}+\Pi^{(7)}_0(M^2),\\
\Pi_1(M^2)&=\int_{4m_c^2}^{s_0}ds\,\rho^{(5)}_1(s)\,e^{-s/M^2}+\Pi^{(7)}_1(M^2),\\
\Pi_2(M^2)&=\int_{4m_c^2}^{s_0}ds\,\rho^{(5)}_2(s)\,e^{-s/M^2},
\end{aligned}
\label{eq:sr3}
\end{equation}
where the superscripts $(3)$, $(5)$, and $(7)$ denote the dimensions of the condensates $\qbarq$, $\mixc$, and $\qbarq\ggc$, respectively. For the molecular current, the spectral densities are
\begin{equation}
\begin{aligned}
\rho^{(3)}_0(s)&=\frac{\qbarq}{8\sqrt2\pi^2}\,(s-4m_c^2)\beta, &
\rho^{(5)}_0(s)&=-\frac{\mixc}{48\sqrt2\pi^2}\,\frac{16m_c^2-3s}{s\beta},\\
\rho^{(5)}_1(s)&=\frac{m_c\mixc}{12\sqrt2\pi^2}\,\frac{s-3m_c^2}{s^2\beta}, &
\rho^{(5)}_2(s)&=\frac{m_c\mixc}{48\sqrt2\pi^2}\,\frac{s-3m_c^2}{s\beta},
\end{aligned}
\label{eq:rho3}
\end{equation}
with $\beta=\sqrt{1-4m_c^2/s}$.

For the diquark--antidiquark current, $\rho_0^{(3)}$ is multiplied by two
and the dimension-five densities are unchanged. The dimension-seven terms $\Pi^{(7)}_J$ are lengthy and are not
presented here.

\subsection{Light-cone sum rules}
\label{sec:lightcone}

In light-cone QCD sum rules, we consider the correlation function between the vacuum and the pion state,
\begin{equation}
\widetilde\Pi_\mu(p,q)=i\int d^4x\,e^{ipx}\,\big\langle\pi^0(q)\big|T\big\{j^\chi(x)\,J^\dagger_\mu(0)\big\}\big|0\big\rangle ,
\label{eq:corrlc}
\end{equation}
with $q^2=0$, and expand the product of the currents near the light cone $x^2=0$.
We use the same Lorentz structures as in the three-point sum rules. For the invariant functions, from the hadronic side we get
\begin{equation}
\widetilde\Pi_J^{\rm had}=\frac{\lambda_X\mathcal N_J\,G_J}{(m_X^2-p'^2)(m_J^2-p^2)}+\dots ,
\label{eq:hadlc}
\end{equation}
where the ellipsis denotes the contributions of higher resonances and continuum states. We apply the double Borel transformation with respect to $-p^2\to M_1^2$ and
$-p'^2\to M_2^2$ and introduce
\begin{equation}
M^2=\frac{M_1^2M_2^2}{M_1^2+M_2^2},\qquad u_0=\frac{M_1^2}{M_1^2+M_2^2},
\label{eq:u0}
\end{equation}
where $M_1^2$ and $M_2^2$ are the Borel parameters of the $\chi_{cJ}$ and $\Xs$ channels, respectively. At leading order, the contribution of the two-particle
distribution amplitudes depends only on $p^2$ and vanishes after the double Borel transformation. In contrast to the sum rule for $g_{D^*D\pi}$, whose leading term is
proportional to the twist-two amplitude $\varphi_\pi(u_0)$~\cite{Belyaev:1994zk}, the couplings $G_J$ therefore start with the exchange of a gluon.

In the background gluon field, the charm-quark propagator is~\cite{Belyaev:1994zk}
\begin{equation}
S^c_G(x,0)=-ig_s\int\frac{d^4k}{(2\pi)^4}\,e^{-ik\cdot x}\int_0^1dv\,\bigg[\frac{(\slashed k+m_c)\,\sigma^{\alpha\beta}}{2(k^2-m_c^2)^2}
-\frac{2iv\,k^\alpha\gamma^\beta}{(k^2-m_c^2)^2}\bigg]G_{\alpha\beta}(vx),
\label{eq:propG}
\end{equation}
where $G_{\alpha\beta}=G^n_{\alpha\beta}t^n$. The matrix elements of the light-quark fields and $G_{\alpha\beta}(vx)$ between the vacuum and the pion are
given by the three-particle distribution amplitudes of twist three and twist four~\cite{Belyaev:1994zk,Ball:1998je,Ball:2006wn}, listed in
Appendix~\ref{app:lcsr}. A gluon with the momentum fraction $\alpha_3$ enters the charm-quark loop with the momentum $uq$, where
$u=v\alpha_3$. After the double Borel transformation, only the value $u=u_0$ contributes, with $u_0$ defined in Eq.~\eqref{eq:u0}.

Another contribution comes from the exchange of a hard gluon between the charm-quark loop, or the covariant derivative of $j_{\rho\sigma}$ in Eq.~\eqref{eq:jchi}, and one
of the light quarks. The light-quark fields are then at different points, and we include their two-particle distribution amplitudes $\varphi_\pi$ of twist two and $\varphi_p$ and $\varphi_\sigma$ of twist
three. The corrections inside the charm-quark loop or inside the pion vertex depend only on $p^2$ and vanish after the double Borel transformation. We calculate the hard-gluon
diagrams in the Feynman gauge with the two-particle distribution amplitudes defined in Ref.~\cite{Ball:2006wn}.

The light-cone sum rules for the couplings are
\begin{equation}
\lambda_X\mathcal N_J\,G_J\,e^{-m_J^2/M_1^2-m_X^2/M_2^2}=\Pi_J^{(q\bar qG)}(M^2,u_0)+\frac{\alpha_sC_F f_\pi}{64\pi^3}\Big[\mathcal H_J^{(2)}(M^2,u_0)
+\mu_\pi\,\mathcal H_J^{(3)}(M^2,u_0)\Big],
\label{eq:srlc}
\end{equation}
with $C_F=4/3$. The first term contains the three-particle distribution amplitudes, and $\mathcal H_J^{(2)}$ and
$\mathcal H_J^{(3)}$ are the hard-gluon contributions of twist two and twist three, whose expressions are quite lengthy and are therefore not presented here. The continuum is subtracted by quark--hadron duality in the variable
$S=(1-u_0)s+u_0s'$, with the effective threshold $S_0=(1-u_0)s_0+u_0s'_0$.

\subsection{Residues, decay constants, and widths}
\label{sec:twopoint}

The residues $\lambda_X$ and the decay constants $f_J$ are determined from the two-point sum rules~\cite{Shifman:1978bx,Reinders:1984sr}
\begin{align}
\lambda_X^2e^{-m_X^2/M^2}&=\int_{4m_c^2}^{s_0}ds\,\rho_X(s)\,e^{-s/M^2},
\label{eq:sr2X}\\
f_J^2m_J^{2n_J}e^{-m_J^2/M^2}&=\int_{4m_c^2}^{s_0}ds\,\rho_{\chi_{cJ}}(s)\,e^{-s/M^2}+\ggc\,\Pi^G_J(M^2),
\label{eq:sr2chi}
\end{align}
with $n_0=n_1=1$, $n_2=3$, and $\Pi^G_2$ neglected. The density $\rho_X$ includes the perturbative term and the condensates $\qbarq$, $\mixc$, $\qbarq^2$, and $\qbarq\mixc$.

Finally, the widths are
\begin{equation}
\Gamma_0=\frac{g_0^2|\vec q_0|^3}{24\pi m_X^2},\qquad
\Gamma_1=\frac{g_1^2|\vec q_1|^3}{12\pi},\qquad
\Gamma_2=\frac{g_2^2\,|\vec q_2|}{24\pi m_X^2}\sum\big|\varepsilon'^*_{\alpha\beta}\varepsilon^\alpha q^\beta\big|^2,
\label{eq:widths}
\end{equation}
where $\vec q_J$ is the pion momentum in the rest frame of the decaying state, and the sum runs over all polarizations. In the heavy-quark limit, the dimension-five terms give $\Gamma_0:\Gamma_1:\Gamma_2=4:3:5$ up to phase space,
in agreement with heavy-quark spin symmetry~\cite{Dubynskiy:2007tj}.

\section{Numerical analysis}
\label{sec:numerics}

\subsection{Input parameters and working regions}
\label{sec:inputs}

The input parameters entering the sum rules are collected in Table~\ref{tab:inputs}. The mixing angle of Eq.~\eqref{eq:Jmix} is obtained from the ratio of the $\Xs\to\rho^0J/\psi$ and $\Xs\to\omega J/\psi$ couplings measured by
the LHCb Collaboration~\cite{LHCb:2022jez}. When the small differences between the masses and decay constants of the $\rho$ and $\omega$ mesons are neglected, $g_\rho/g_\omega=\tan(45^\circ-\theta)$~\cite{Wang:2023sii}, which gives
$\theta=(\thetaMix\pm\thetaErr)^\circ$ and $\xi=\cThetaVal$.

\begin{table}[!htbp]
\caption{The values of the input parameters used in the numerical analysis. The quark masses are
$\overline{\rm MS}$ masses. The condensates are quoted at $\mu=1~\GeV$, and the parameters of the distribution amplitudes at $\mu=\muDA~\GeV$.}
\label{tab:inputs}
\begin{ruledtabular}
\begin{tabular}{ll}
Parameter & Value \\
\hline
$m_c(m_c)$ & $1.2729\pm0.0027~\GeV$~\cite{ParticleDataGroup:2026mpi} \\
$\qbarq$ & $-(0.24\pm0.01)^3~\GeV^3$~\cite{Wang:2023sii} \\
$\mixc/\qbarq$ & $0.8\pm0.2~\GeV^2$~\cite{Ioffe:2005ym} \\
$\GGc$ & $0.012\pm0.004~\GeV^4$~\cite{Shifman:1978bx} \\
$f_\pi$ & $130.2\pm1.2~\MeV$~\cite{ParticleDataGroup:2026mpi} \\
$\mu_\pi(1.5~\GeV)$ & $2.63\pm0.03~\GeV$~\cite{Khodjamirian:2020mlb} \\
$m_{\Xs}$, $\Gamma_{\Xs}$ & $3871.64\pm0.06~\MeV$, $1.19\pm0.21~\MeV$~\cite{ParticleDataGroup:2026mpi} \\
$m_{\chi_{c0}}$, $m_{\chi_{c1}}$, $m_{\chi_{c2}}$ & $3415.50$, $3510.67$, $3556.17~\MeV$~\cite{ParticleDataGroup:2026mpi} \\
$\theta$ & $(28.8\pm2.1)^\circ$~\cite{LHCb:2022jez} \\
$\alpha_s(1.5~\GeV)$ & $0.35\pm0.05$~\cite{ParticleDataGroup:2026mpi} \\
$f_{3\pi}$ & $0.0036\pm0.0012~\GeV^2$~\cite{Ball:2006wn,Khodjamirian:2020mlb} \\
$\omega_3$ & $-1.2\pm0.6$~\cite{Ball:2006wn,Khodjamirian:2020mlb} \\

\end{tabular}
\end{ruledtabular}
\end{table}

In all sum rules, the continuum threshold is chosen as $\sqrt{s_0}=m_X+\sqsZeroX\pm\sqsZeroErr~\GeV$ in the $X$ channel and as $\sqrt{s_0}=m_J+\sqsZeroChi\pm\sqsZeroErr~\GeV$ in the $\chi_{cJ}$ channels.
The Borel windows are chosen such that the pole contribution is at least $\PCmin\%$ at the central thresholds. For the residues, the lower limit follows from the requirement that the
dimension-eight term stays below $\DeightMax\%$, and for the decay constants, the gluon condensate contributes between $-\GluonShareMax\%$ and $-\GluonShareMin\%$. The working regions are given in Table~\ref{tab:ranges}.
For the couplings, in addition, the term of the highest dimension should be small and the couplings should depend weakly on $M^2$. We use
\begin{equation}
\MsMin~\GeV^2\le M^2\le\MsMax~\GeV^2
\label{eq:window}
\end{equation}
in the three-point and in the light-cone sum rules.

The analysis of the two-point sum rules leads to the residues and decay constants collected in Table~\ref{tab:twopoint}.

\begin{table}[!htbp]
\caption{Continuum thresholds, used in all sum rules, and Borel windows of the two-point sum rules. For the couplings, the window is given in Eq.~\eqref{eq:window}.}
\label{tab:ranges}
\begin{ruledtabular}
\begin{tabular}{lcc}
Channel & $s_0$ ($\GeV^2$) & $M^2$ ($\GeV^2$) \\
\hline
$X(3872)$, molecular & $19.1$--$20.9$ & $2.2$--$3.0$ \\
$X(3872)$, diquark--antidiquark & $19.1$--$20.9$ & $2.4$--$2.9$ \\
$\chi_{c0}$ & $14.6$--$16.1$ & $2.5$--$4.0$ \\
$\chi_{c1}$ & $15.3$--$16.9$ & $2.5$--$4.0$ \\
$\chi_{c2}$ & $15.7$--$17.3$ & $2.5$--$4.0$ \\

\end{tabular}
\end{ruledtabular}
\end{table}

\begin{table}[!htbp]
\caption{Residues of the $X$ currents and decay constants of the $\chi_{cJ}$ mesons from the two-point sum rules.}
\label{tab:twopoint}
\begin{ruledtabular}
\begin{tabular}{lc}
Quantity & Value \\
\hline
$\lambda_X$ molecular ($10^{-2}~\GeV^5$) & $1.62\pm0.12$ \\
$\lambda_X$ diquark--antidiquark ($10^{-2}~\GeV^5$) & $1.73\pm0.16$ \\
$f_{\chi_{c0}}$ ($\GeV$) & $0.27\pm0.01$ \\
$f_{\chi_{c1}}$ ($\GeV$) & $0.25\pm0.01$ \\
$f_{\chi_{c2}}$ ($10^{-2}$) & $2.31\pm0.07$ \\

\end{tabular}
\end{ruledtabular}
\end{table}

The results given below are the medians and the
central $68\%$ intervals of a Monte Carlo analysis, in which the input parameters, $M^2$, and the thresholds are varied within their uncertainties and working regions.
The widths are given at $\theta=\thetaMix^\circ$; the uncertainty of $\theta$ changes all of them by a common factor of about $25\%$ and is not included.

\subsection{Results of the three-point sum rules}
\label{sec:res3pt}

We present the coupling constants of the $\Xs\to\pi^0\chi_{cJ}$ decays in Table~\ref{tab:results}. For $\chi_{c0}$, the factorizable leading term is not included.
In the condensate terms, we use $\mu_\pi=-2\qbarq/f_\pi^2$, so that the quark condensate cancels in the ratio $\qbarq/\mu_\pi$.
The results contain the exchange of a hard gluon, calculated with the same double Borel transformation and the same inputs as in Eq.~\eqref{eq:srlc}. It increases $G_0$, $G_1$, and $G_2$ by factors of $\HardGZeroMin$--$\HardGZeroMax$, $\HardGOneMin$--$\HardGOneMax$, and $\HardGTwoMin$--$\HardGTwoMax$, respectively.
In the window of Eq.~\eqref{eq:window}, $G_1$ and $G_2$ change by $\GtotOneVarA\%$ and $\GtotTwoVarA\%$ for $C'_J=0$ and by $\GtotOneVarB\%$ and $\GtotTwoVarB\%$ after the elimination, and the pole contribution is
$\PoleTotMin$--$\PoleTotMax\%$. The dimension-seven term adds $\DsevenOneNew\%$ to the dimension-five term of $\chi_{c1}$.

The two currents give nearly the same couplings, because only their residues differ. Without the hard gluon, we obtain $\Gamma_1=\ConnOneDiqA~\keV$ for the diquark--antidiquark
current and $C'_1=0$. This is larger than the value $1.6~\keV$ of Ref.~\cite{Wang:2023sii}, mainly because of the normalization of $\rho_1^{(5)}$ and the smaller $\lambda_X$ and $f_{\chi_{c1}}$.

\begin{table}[!htbp]
\caption{Couplings (with the isospin factor $\xi$ removed) of $\Xs\to\pi^0\chi_{cJ}$ from the three-point sum rules with the hard gluon, for the two currents and the two prescriptions for $C'_J$.}
\label{tab:results}
\begin{ruledtabular}
\begin{tabular}{lcccc}
 & \multicolumn{2}{c}{Molecular} & \multicolumn{2}{c}{Diquark--antidiquark} \\
Quantity & $C'_J=0$ & $C'_J$ eliminated & $C'_J=0$ & $C'_J$ eliminated \\
\hline
$G_0$ & $1.51^{+0.26}_{-0.23}$ & $2.19^{+0.45}_{-0.40}$ & $1.41^{+0.28}_{-0.23}$ & $2.05^{+0.49}_{-0.41}$ \\
$G_1$ ($\GeV^{-1}$) & $0.42^{+0.10}_{-0.09}$ & $0.53^{+0.16}_{-0.13}$ & $0.39^{+0.11}_{-0.09}$ & $0.50^{+0.17}_{-0.13}$ \\
$G_2$ & $3.09^{+0.58}_{-0.50}$ & $3.31^{+0.68}_{-0.58}$ & $2.89^{+0.64}_{-0.51}$ & $3.11^{+0.72}_{-0.59}$ \\

\end{tabular}
\end{ruledtabular}
\end{table}

When the leading term of $\chi_{c0}$ is attributed to the $\Xs$, the condensate terms alone give $\Gamma_0=\GammaZeroWinA~\keV$ for $C'_0=0$, close to the value $\GammaZeroExp~\keV$ derived from the Belle and
Belle~II measurement~\cite{Belle:2026eoy}, and $\GammaZeroWinB~\keV$ after the elimination of $C'_0$. This width is determined by the assumption on $C'_0$, as expected for a factorizable term, and we do not use it.

\subsection{Results of the light-cone sum rules}
\label{sec:reslc}

In the light-cone sum rules of Eq.~\eqref{eq:srlc}, the parameters of the three-particle distribution amplitudes are taken from Ref.~\cite{Ball:2006wn} at the scale $\mu=\muDA~\GeV$, as in the recent light-cone sum rules for
$g_{D^*D\pi}$~\cite{Khodjamirian:2020mlb}, and $\alpha_s$ and $\mu_\pi$ in the hard-gluon term are taken at the same scale. The two-particle amplitudes are used in their asymptotic form,
$\varphi_\pi(u)=\varphi_\sigma(u)=6u(1-u)$ and $\varphi_p(u)=1$. The Borel parameters are taken as $M_1^2/M_2^2=m_J^2/m_X^2$, which gives $u_0=m_J^2/(m_J^2+m_X^2)=\UnatZero$, $\UnatOne$, and $\UnatTwo$ for $J=0$, $1$, and $2$.
We keep $u_0$ at these values.

\begin{figure}[!htbp]
\centering
\includegraphics[width=\linewidth]{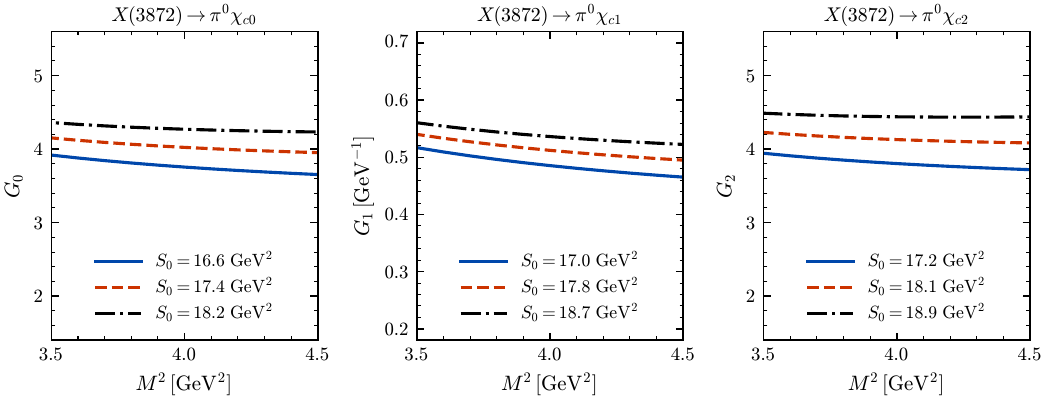}
\caption{Dependence of the couplings $G_0$ (left), $G_1$ (middle), and $G_2$ (right) of the molecular current on the Borel parameter $M^2$ in the
light-cone sum rules at $u_0=m_J^2/(m_J^2+m_X^2)$, for three values of the effective threshold $S_0=(1-u_0)s_0+u_0s'_0$. The other inputs are kept at their central values.}
\label{fig:lcsr}
\end{figure}

Figure~\ref{fig:lcsr} shows the couplings in the window of Eq.~\eqref{eq:window}.

The couplings are presented in Table~\ref{tab:lcresults}, and the widths in Table~\ref{tab:summary}. The two currents give nearly the same results, so these decays cannot distinguish between a molecular and a diquark--antidiquark structure of the $\Xs$. The largest uncertainties of $\Gamma_0$ come from
$f_{3\pi}$ ($\BuF\%$), the twist-four parameters ($\BuFour\%$), and $\lambda_X$ ($\BuLam\%$). In the ratios of the widths, $\theta$ and $\lambda_X$ cancel.
At $M^2=\MsMid~\GeV^2$, the exchange of a hard gluon contributes $\ShHardZero\%$, $\ShHardOne\%$, and $\ShHardTwo\%$ of $G_0$, $G_1$, and $G_2$, respectively.

\begin{table}[!htbp]
\caption{Couplings (with the isospin factor $\xi$ removed) of $\Xs\to\pi^0\chi_{cJ}$ from the light-cone sum rules for the two currents.}
\label{tab:lcresults}
\begin{ruledtabular}
\begin{tabular}{lcc}
Quantity & Molecular & Diquark--antidiquark \\
\hline
$G_0$ & $4.02^{+0.75}_{-0.77}$ & $3.76^{+0.76}_{-0.74}$ \\
$G_1$ ($\GeV^{-1}$) & $0.51\pm0.13$ & $0.48^{+0.13}_{-0.12}$ \\
$G_2$ & $4.13^{+0.77}_{-0.71}$ & $3.87^{+0.75}_{-0.70}$ \\

\end{tabular}
\end{ruledtabular}
\end{table}

\subsection{Comparison with experiment and other approaches}
\label{sec:comparison}

The widths and their ratios are compared with experiment in Table~\ref{tab:summary}. In the three-point sum rules, both ratios lie below the lower limits of Ref.~\cite{Belle:2026eoy}, so this method does not
reproduce the observed dominance of the $\pi^0\chi_{c0}$ channel.

The result of the light-cone sum rules is compatible with the measured $\Gamma_0$ and with both
experimental values of $\Gamma_1$. The width $\Gamma_2$ is below the upper limits, although its uncertainty extends above the BESIII limit, and agrees with the value $\GammaTwoSig~\keV$ that corresponds to the $2.6\sigma$ signal of
Ref.~\cite{Belle:2026eoy}. For the molecular current, both lower limits on the ratios are satisfied in $\LCokMol\%$ of the Monte Carlo samples, and the BESIII limit on $\Gamma_0/\Gamma_1$ in $\ShBesRat\%$.

\begin{table}[!htbp]
\caption{Widths (in $\keV$) of $\Xs\to\pi^0\chi_{cJ}$ and their ratios, compared with experiment.
The experimental widths are derived from Refs.~\cite{Belle:2026eoy,BESIII:2019esk} with $\Gamma_X=\GammaXexp~\MeV$ and $\mathcal{B}(\Xs\to\pi^+\pi^-J/\psi)=(4.3\pm1.4)\%$~\cite{ParticleDataGroup:2026mpi}. The limits are given at the $90\%$ level.}
\label{tab:summary}
\begin{ruledtabular}
\begin{tabular}{lccccc}
 & $\Gamma_0$ & $\Gamma_1$ & $\Gamma_2$ & $\Gamma_0/\Gamma_1$ & $\Gamma_0/\Gamma_2$ \\
\hline
Molecular current &&&&& \\
\quad Three-point sum rules, $C'_J=0$ & $10.8^{+4.0}_{-3.1}$ & $11.6^{+6.5}_{-4.5}$ & $26.6^{+11.0}_{-7.9}$ & $0.93^{+0.36}_{-0.23}$ & $0.40^{+0.06}_{-0.05}$ \\
\quad Three-point sum rules, $C'_J$ eliminated & $22.8^{+10.4}_{-7.6}$ & $19.2^{+13.3}_{-8.2}$ & $30.6^{+14.0}_{-9.7}$ & $1.19^{+0.31}_{-0.24}$ & $0.74\pm0.07$ \\
\quad Light-cone sum rules & $77^{+31}_{-27}$ & $17.5^{+10.1}_{-7.6}$ & $48^{+19}_{-15}$ & $4.27^{+1.59}_{-0.88}$ & $1.57^{+0.36}_{-0.27}$ \\
Diquark--antidiquark current &&&&& \\
\quad Three-point sum rules, $C'_J=0$ & $9.5^{+4.1}_{-2.8}$ & $10.1^{+6.7}_{-4.2}$ & $23.2^{+11.4}_{-7.5}$ & $0.93^{+0.36}_{-0.24}$ & $0.41^{+0.06}_{-0.05}$ \\
\quad Three-point sum rules, $C'_J$ eliminated & $20.0^{+10.6}_{-7.1}$ & $16.8^{+12.9}_{-7.6}$ & $27.0^{+14.0}_{-9.3}$ & $1.19^{+0.31}_{-0.23}$ & $0.74\pm0.07$ \\
\quad Light-cone sum rules & $67^{+30}_{-24}$ & $15.5^{+9.1}_{-6.9}$ & $42^{+18}_{-14}$ & $4.26^{+1.60}_{-0.87}$ & $1.57^{+0.36}_{-0.26}$ \\
\hline
Belle and Belle~II~\cite{Belle:2026eoy} & $118\pm61$ & $15\pm13$ & $<92$ & $>2.6$ & $>1.3$ \\
BESIII~\cite{BESIII:2019esk,BESIII:2022kow} & -- & $45^{+24}_{-22}$ & $<56$ & $<4.5$ & -- \\

\end{tabular}
\end{ruledtabular}
\end{table}

\begin{figure}[!htbp]
\centering
\includegraphics[width=\linewidth]{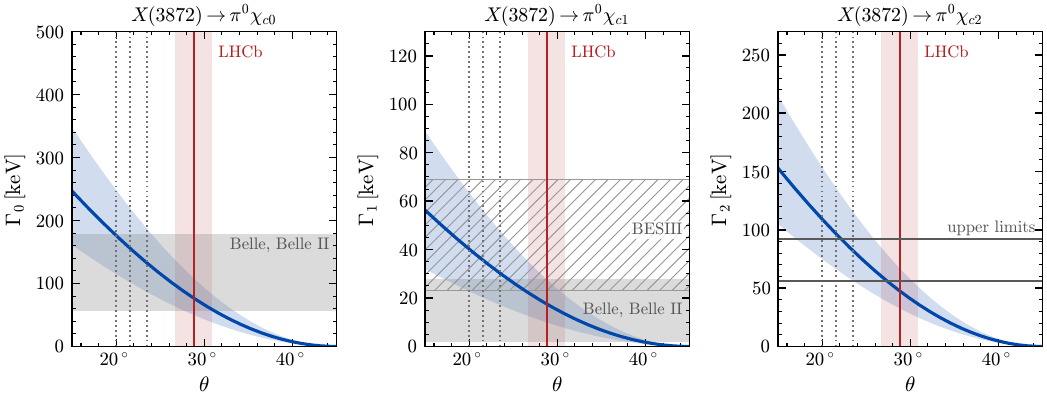}
\caption{Widths of $\Xs\to\pi^0\chi_{cJ}$ as functions of the mixing angle $\theta$ from the light-cone sum rules for the molecular current, with their $68\%$ bands, compared with the measurements of Belle and Belle~II~\cite{Belle:2026eoy},
BESIII~\cite{BESIII:2019esk}, and LHCb~\cite{LHCb:2022jez}. Of the two upper limits on $\Gamma_2$, the lower one is from BESIII. The dotted lines mark $\thetaMaiani^\circ$~\cite{Maiani:2004vq}, $\thetaWang^\circ$~\cite{Wang:2023sii}, and $\thetaNN^\circ$~\cite{Navarra:2006nd}.}
\label{fig:theta}
\end{figure}

The widths depend on $\theta$ only through $\xi^2=(1-\sin2\theta)/2$. Figure~\ref{fig:theta} shows them together with the experimental values, the angle obtained from the LHCb measurement, and
the angles obtained earlier from the $J/\psi\pi\pi\pi$ and $J/\psi\pi\pi$ modes~\cite{Maiani:2004vq,Wang:2023sii,Navarra:2006nd}. The measured value of
$\Gamma_0$ is reproduced within $1\sigma$ for $\theta\simeq\ThCenMin^\circ$--$\ThCenMax^\circ$.

The ratios of the widths are compared with other approaches in Table~\ref{tab:comparison}. The ratio $\Gamma_0/\Gamma_2$ of the light-cone sum rule lies within the range
of the other approaches for a four-quark or molecular state, whereas $\Gamma_1/\Gamma_2$ is smaller than in all of them.

\begin{table}[!htbp]
\caption{The ratios $\Gamma_0:\Gamma_1:\Gamma_2$, normalized to $\Gamma_2=1$, in different approaches. Our results from the three-point (QCD SR) and the light-cone sum rules (LCSR) are given for the molecular current.}
\label{tab:comparison}
\begin{ruledtabular}
\begin{tabular}{lc}
Approach / Ref. & $\Gamma_0:\Gamma_1:\Gamma_2$ \\
\hline
Charmonium, multipole expansion~\cite{Dubynskiy:2007tj} & $0:2.70:1$ \\
Four-quark state, heavy-quark spin symmetry~\cite{Dubynskiy:2007tj} & $2.88:0.97:1$ \\
$X$EFT, LO~\cite{Fleming:2008yn} & $4.76:1.57:1$ \\
$X$EFT, NLO~\cite{Fleming:2008yn} & $(3.01$--$4.11):(1.06$--$1.38):1$ \\
$X$EFT with charged and neutral loops~\cite{Mehen:2015efa} & $3.2:1.2:1$ \\
Phenomenological Lagrangian~\cite{Dong:2009yp} & $2.76:0.74:1$ \\
Friedrichs scheme~\cite{Zhou:2019swr} & $1.5:1.3:1$ \\
Triangle loops~\cite{Wu:2021udi} & $(1.15$--$1.62):(0.70$--$0.92):1$ \\
This work (QCD SR), $C'_J=0$ & $0.40:0.44:1$ \\
This work (QCD SR), $C'_J$ eliminated & $0.74:0.62:1$ \\
This work (LCSR) & $1.57:0.37:1$ \\

\end{tabular}
\end{ruledtabular}
\end{table}

\section{Conclusion}
\label{sec:conclusion}

We have studied the isospin-violating decays $\Xs\to\pi^0\chi_{cJ}$ ($J=0,1,2$) with three-point and light-cone QCD sum rules, using molecular and diquark--antidiquark currents. The three-point sum rules do not reproduce the observed
dominance of the $\pi^0\chi_{c0}$ channel. The light-cone sum rules, in which a double Borel transformation suppresses the higher states of the $\Xs$ channel, give $\Gamma_0=\LCZeroMol~\keV$, $\Gamma_1=\LCOneMol~\keV$, and
$\Gamma_2=\LCTwoMol~\keV$ for the molecular current. The ratios $\Gamma_0/\Gamma_1=\LCRzeroOneErr$ and $\Gamma_0/\Gamma_2=\LCRzeroTwoErr$ are nearly the same for both currents. These results are compatible with the measurements of the Belle,
Belle~II, and BESIII Collaborations.

Better
knowledge of the three-particle distribution amplitudes of the pion, for example from lattice QCD, would improve the predictions. More precise measurements of $\Gamma_1$ and $\Gamma_2$ at Belle~II and BESIII would test the
hierarchy $\Gamma_0>\Gamma_2>\Gamma_1$. The same method can be applied to other decays of four-quark states into two mesons.

\appendix

\section{Three-particle distribution amplitudes and light-cone sum rules}
\label{app:lcsr}

In this appendix, we give the contribution $\Pi_J^{(q\bar qG)}$ of the three-particle distribution amplitudes to Eq.~\eqref{eq:srlc}. Following Ref.~\cite{Ball:2006wn}, the matrix
elements for one light-quark flavor are
\begin{equation}
\begin{aligned}
\langle\pi(q)|\bar q(0)\sigma_{\mu\nu}\gamma_5g_sG_{\alpha\beta}(vx)q(0)|0\rangle&=if_{3\pi}\big[q_\alpha(q_\mu g_{\nu\beta}-q_\nu g_{\mu\beta})-(\alpha\leftrightarrow\beta)\big]
\int\mathcal D\alpha\,e^{iv\alpha_3q\cdot x}\,\Phi_{3}(\underline\alpha),\\
\langle\pi(q)|\bar q(0)\gamma_\mu g_s\widetilde G_{\alpha\beta}(vx)q(0)|0\rangle&=if_\pi\int\mathcal D\alpha\,e^{iv\alpha_3q\cdot x}\bigg\{\big(q_\beta g_{\alpha\mu}-q_\alpha g_{\beta\mu}\big)\widetilde\Psi_4(\underline\alpha)\\
&\qquad+q_\mu\,\frac{q_\alpha x_\beta-q_\beta x_\alpha}{q\cdot x}\,\big[\widetilde\Phi_4(\underline\alpha)+\widetilde\Psi_4(\underline\alpha)\big]\bigg\},
\end{aligned}
\label{eq:da3}
\end{equation}
where $\widetilde G_{\alpha\beta}=\frac12\epsilon_{\alpha\beta\rho\sigma}G^{\rho\sigma}$ and $\underline\alpha=\{\alpha_1,\alpha_2,\alpha_3\}$ are the momentum fractions of the quark, the antiquark, and the
gluon. The matrix elements with $\gamma_\mu\gamma_5G_{\alpha\beta}$ are antisymmetric in $\alpha_1\leftrightarrow\alpha_2$ and vanish here, because the light quarks are at the same point.
Only the amplitudes integrated over $\alpha_1$ at fixed $\alpha_3=\alpha$ are needed,
\begin{equation}
\begin{aligned}
\phi_3(\alpha)&=60f_{3\pi}\,\alpha^2(1-\alpha)^3\Big[1+\frac{\omega_3}{2}(7\alpha-3)\Big],\\
\psi_4(\alpha)&=30f_\pi\delta^2\,\alpha^2(1-\alpha)^2\Big[\frac13-\frac{21}{4}\,\omega_4(2\alpha-1)\Big],\\
\phi_4(\alpha)&=-20f_\pi\delta^2\,\alpha(1-\alpha)^3\Big[\frac13-\frac{21}{8}\,\omega_4(3\alpha-1)\Big],
\end{aligned}
\label{eq:daint}
\end{equation}
for $f_{3\pi}\Phi_3$, $f_\pi\widetilde\Psi_4$, and $f_\pi\widetilde\Phi_4$, respectively. The parameters $f_{3\pi}$ and $\omega_3$ are given in Table~\ref{tab:inputs}, and we use $\delta^2=\deltaPi~\GeV^2$ and $\omega_4=\omegaFour$~\cite{Ball:2006wn,Khodjamirian:2020mlb} at the same scale.

With $u=v\alpha_3$, we define
\begin{equation}
I_a[\phi](u)=\int_u^1\frac{d\alpha}{\alpha}\Big(\frac u\alpha\Big)^a\phi(\alpha),\qquad
h(\alpha)=\int_\alpha^1d\alpha'\,\big[\phi_4(\alpha')+\psi_4(\alpha')\big],\qquad
\Lambda_0=-\ln\Delta,\qquad \Lambda_j=\frac{\Gamma(j)}{\Delta^j},
\label{eq:defI}
\end{equation}
where $\Delta=m_c^2-y(p+uq)^2$, $y=z(1-z)$, and $h$ results from the factor $1/(q\cdot x)$ after partial integration. For the molecular current, the invariant functions are
\begin{equation}
\widetilde\Pi_J=\frac{\sqrt2}{16\pi^2}\int_0^1dz\int_0^1du\;\mathcal T_J ,
\label{eq:lcT}
\end{equation}
with
\begin{equation}
\begin{aligned}
\mathcal T_0={}&6(I_0-I_1)[\psi_4]\,\Lambda_0+\Big\{4y(u-1)(p\cdot q)\,I_1[\psi_4]-4m_c^2I_1[\psi_4]-4y(p\cdot q)\,I_1[h]\\
&-2m_c(p\cdot q)\big((1-4y)I_0+4yI_1\big)[\phi_3]\Big\}\Lambda_1,\\
\mathcal T_1={}&\Big\{2m_c\big((1-4y)I_0+2yI_1\big)[\psi_4]+2y(p\cdot q)\,I_1[\phi_3]\Big\}\Lambda_1-2m_cy(1-4y)(p\cdot q)\,I_1[h]\,\Lambda_2,\\
\mathcal T_2={}&\Big\{2m_cI_1[\psi_4]+\frac12(1+2y)(p\cdot q)\,I_1[\phi_3]\Big\}\Lambda_0+\Big\{m_c^3I_1[\psi_4]-m_cyu(p\cdot q)\,I_1[\psi_4]\\
&+m_c(1-2y)u(p\cdot q)\,I_0[\psi_4]-\frac12m_c(1-2y)(p\cdot q)\,I_1[h]+y(1-4y)u(p\cdot q)^2I_1[\phi_3]\\
&+2m_c^2y(p\cdot q)\,I_1[\phi_3]\Big\}\Lambda_1-m_cy(1-2y)u(p\cdot q)^2I_1[h]\,\Lambda_2 .
\end{aligned}
\label{eq:lcA}
\end{equation}
The argument $u$ of $I_a$ is suppressed. With $p\cdot q=(p'^2-p^2)/2$, the double Borel transformation and the continuum subtraction replace each term by
\begin{equation}
\int_0^1du\,f(u)\,(p\cdot q)^k\Lambda_j\;\to\;\Big(-\frac12\Big)^k\,\frac{f^{(k)}(u_0)}{y^j\,\Gamma(n)}\int_{m_c^2/y}^{S_0}ds\,\Big(s-\frac{m_c^2}{y}\Big)^{n-1}e^{-s/M^2},\qquad n=2+k-j,
\label{eq:lcborel}
\end{equation}
where $f^{(k)}$ is the $k$th derivative of the complete function of $u$, and only the region $m_c^2/y<S_0$ contributes to the integral over $z$.

\clearpage
\bibliographystyle{utcaps_mod}
\bibliography{all}

\end{document}